# Highly correlated charge jumps in gamma-irradiated semiconductor quantum devices

J. J. Lou[1], R. M. Oszwaldowski[2], A. R. Mills[2], E. Acuna[3], M. D. Reed[3], J. J. Lutz[4], S. Misra[4], W. Mengesha[5], P. A. Sharma[4], D. R. Luhman[4], R. M. Jock[4], and S. G. Carter[2]

[1]University of Maryland, College Park, MD 20742
[2]Laboratory for Physical Sciences, College Park, MD 20740
[3]HRL Laboratories, LLC, 3011 Malibu Canyon Road, Malibu, California 90265, USA
[4]Sandia National Laboratories, PO Box 5800, Albuquerque, New Mexico, 87185, USA
[5]Sandia National Laboratories, PO Box 969, Livermore, California, 94550, USA

Abstract

Background ionizing radiation is a concern for solid state quantum computing technology due to observations of errors correlated over many superconducting qubits fabricated on the same substrate. The effect of ionizing radiation has not been studied for spin qubits based on semiconductor quantum dots. We perform experiments that show a systematic shift of the loading voltages of a pair of Si/SiGe quantum dot charge sensors when exposed to a source of gamma radiation approximately 1000 times higher than background. The shift is interpreted as originating from the filling of traps near the sensors as bursts of carriers are generated by Compton scattering of gamma rays. Many discrete jumps occur during the shifts, and we find that these jumps are highly correlated between the two sensors, which are separated by 420 nm. After shifting saturates on a timescale of 10 hours, these jumps largely cease. We develop a numerical approach that combines Monte Carlo simulations for charge transport (Geant4/G4CMP) with an electrostatic model of the distribution of correlated jump amplitudes. Our results indicate that the traps inducing the jumps are likely several microns away from the sensors and that multiple traps are filled for each jump. This work lays the groundwork for future research aimed at understanding charge-induced radiation effects in spin qubits.

## I. INTRODUCTION

Natural and anthropogenic background radiation represents a continuous and inescapable source of upset events for solid-state qubits. Several years ago, the superconducting qubit community reported frequent device upsets that were attributed to cosmic radiation [1]. A significant portion of these radiation-induced errors were characterized as correlated errors [2,3], which pose particular challenges due to their resilience against conventional quantum error-correction schemes [4,5,6,7]. The extraterrestrial origin of this radiation was confirmed by conducting operations deep underground, where a marked reduction in the upset rate was observed [8,9]. However, even in this controlled subterranean environment, additional radiation sources were identified, including the components of the dilution refrigerator and the sample holder. Naturally-occurring background radiation from building materials (e.g., cement, soil, etc.) as well as the setup holding the chip, will contribute to the total dose [10,11].

In superconducting qubit devices, radiation-induced upsets have been correlated with temporary increases in background phonon levels and charge noise. While a transient increase in phonons may also affect spin qubits, in this article we focus on the charge environment. In particular, carrier trapping is suspected to be a possible source of radiation-induced errors, though this has never been explicitly demonstrated. This phenomenon is reminiscent of the radiation effects observed in classical CMOS devices [12,13,14] and in cryogenic radiation detectors [15,16], where ionizing radiation can generate electron-hole pairs that lead to charge accumulation and potential device malfunctions. We note also cryogenic experiments on Si/SiGe quantum devices in which laser illumination strongly influenced the charge environment [17,18].

As radiation transits across a semiconductor material, it deposits energy that creates electron-hole pairs and phonons. The charge carriers drift and diffuse throughout the material until they undergo either trapping or recombination. The number of carriers that become trapped depends strongly on material characteristics, such as the doping levels and the composition and quality of the substrate, interfaces, and layers within the device stack. For Si/SiGe quantum-well-based quantum dot (QD) qubits specifically [19,20], the strained Si quantum well, hosting the QDs, is usually grown on a relaxed SiGe buffer layer with a mismatched lattice constant. The mismatch leads to the introduction of dislocation defects, atomic steps, and crosshatch patterns near the Si substrate [21,22,23,24]. This defective buffer layer is then terminated with a chemical-mechanical polishing (CMP) step before growth of the Si/SiGe quantum well layers.

During a radiation event, it can be reasonably assumed that the vast majority of energy is deposited in the substrate layer due to its relatively large volume. The exact locations where the newly liberated charge carriers become trapped are uncertain, which complicates modeling of their behavior. Primary candidates for trapping locations are the SiGe graded buffer, CMP interface, or oxide layers. Traps with low density are also expected in the Si substrate. Once trapped, these charges generate electric fields that can lead to a significant effect on the quantum dot potential, which may affect the operating voltages needed for high fidelity operation.

Here, we focus on the effects of gamma radiation on a pair of Si/SiGe quantum-dot charge sensors (DCS). They are a natural choice for detecting changes in the charge environment and provide a proxy for effects on qubits. A Cs-137 source produces a flux of gamma rays at the device that is about 1000 times background levels in order to observe radiation effects on a faster timescale. We find that Coulomb peaks of both sensors, used to measure nearby charge, shift up in voltage during irradiation, until reaching a plateau on a 10-hour timescale. The new sensor peak positions are retained for at least 4 days after the source is removed. While the sensor peaks are shifting, discrete jumps in the two sensors are observed that are highly correlated, both in time and amplitude. These jumps mostly cease once the plateau is reached. As discussed below, we interpret this behavior in terms of the filling of traps by bursts of electrons generated by Compton scattering of gamma rays.

To model this effect, we determine the flux of electrons incident on the interface between the Si substrate and the SiGe graded buffer of the device. This is done using the extensively verified Monte-Carlo code Geant4 [25,26,27] and its recent extension for low-energy secondaries G4CMP [28]. Given the flux, we use a simple electrostatic model to interpret the jumps correlated (registered) on both charge sensors. By comparing the experimental data to this model, we deduce the predominant location of the filled traps.

This paper is organized as follows. Sec. II outlines the experimental design, including device information, the radiation source and its placement relative to the dilution refrigerator, and the approach used to monitor radiation-induced changes. Sec. III and IV present the experimental and simulation results, respectively. Sec. V concludes with a summary of the study and directions for future work.

## II. EXPERIMENTAL SETUP AND METHODS

We use a six-dot single-layer etch-defined gate electrode (SLEDGE) device from HRL for our investigation of the effects of gamma radiation. The device is similar to the one detailed in Ref [19]. Its heterostructure is grown on a high resistivity silicon substrate (3-5 kΩ cm). Growth starts with a 3 $\mu$m graded SiGe buffer, capped with 1.5 $\mu$m $Si_{0.7}Ge_{0.3}$, followed by CMP, which removes about 0.5 $\mu$m of SiGe. Thus, the entire SiGe buffer is 4 μm thick. The subsequent layers are 170 nm of $Si_{0.7}Ge_{0.3}$, a 3-nm-thick Si quantum well, and 60-nm-thick $Si_{0.7}Ge_{0.3}$ capping layer as shown in Fig. 1(a). As shown in Fig. 1(b), the device is a linear array containing the qubit dots, defined using the plunger gates (P) with barrier gates (X) interspersed to modulate the exchange interaction, as well as two proximal sensors DCS1 and DCS2, defined by the gates “M1” and “M2,” respectively. It has a plunger gate-to-plunger gate pitch (P-P) of 140 nm, giving an M1 to M2 distance of 420 nm. In these experiments, the linear array is emptied, and only the two DCS are measured.

The SLEDGE device is irradiated with an encapsulated Cs-137 source, whose half-life, 30.04 years [29], is conveniently much longer than the duration of our experiment. The source’s approximate activity is 372 μCi, and it emits gamma ($E_\gamma \simeq 0.662$ MeV [30]) and beta radiation. After applying the branching fraction 85.1%, the corresponding monoenergetic gamma emission rate is $R_\gamma = 1.17 \cdot 10^7 \mathrm{s}^{-1}$.

The Cs-137 source is placed just below the dilution refrigerator, thus the beta radiation emitted towards the device in the fridge is practically eliminated by the vacuum can and heat shields. Before the main experiment, we place a scintillator detector in an identical fridge at room temperature, approximately at the position of the SLEDGE device. The recorded spectrum shows that the gamma photon count rate is about 1300 times the background, demonstrating that the radiation easily penetrates to the position of the device.

We use the DCS to track the effects of gamma radiation on the device. Conductance in a DCS occurs when its QD potential is set to a transition between charge states of the QD. This leads to Coulomb peaks in conductance as the sensor dot gates are swept [See Fig. 1(c)]. This conductance is measured by applying a small 1 MHz oscillating voltage to the center conducting channel located under B2 and measuring the current going through the channels under B1/B3, amplifying the signals with homebuilt cryogenic amplifiers. The signals are demodulated and integrated for 50 μs.

To measure changes in the electrostatic environment of the device, we sequentially sweep both sensor-dot gate-voltages $V_{M1,2}$ as a function of time and fit the Coulomb peaks to Gaussians. Sweeps consist of 800 points with a 63 μV step size. $V_{M1}$ is swept followed immediately by a sweep of $V_{M2}$, with each sweep having a duration of 50 ms. The two sweeps are followed by a 400 ms idle interval, and the whole sequence is repeated with period $T = 0.5$ s over the course of the experiment.

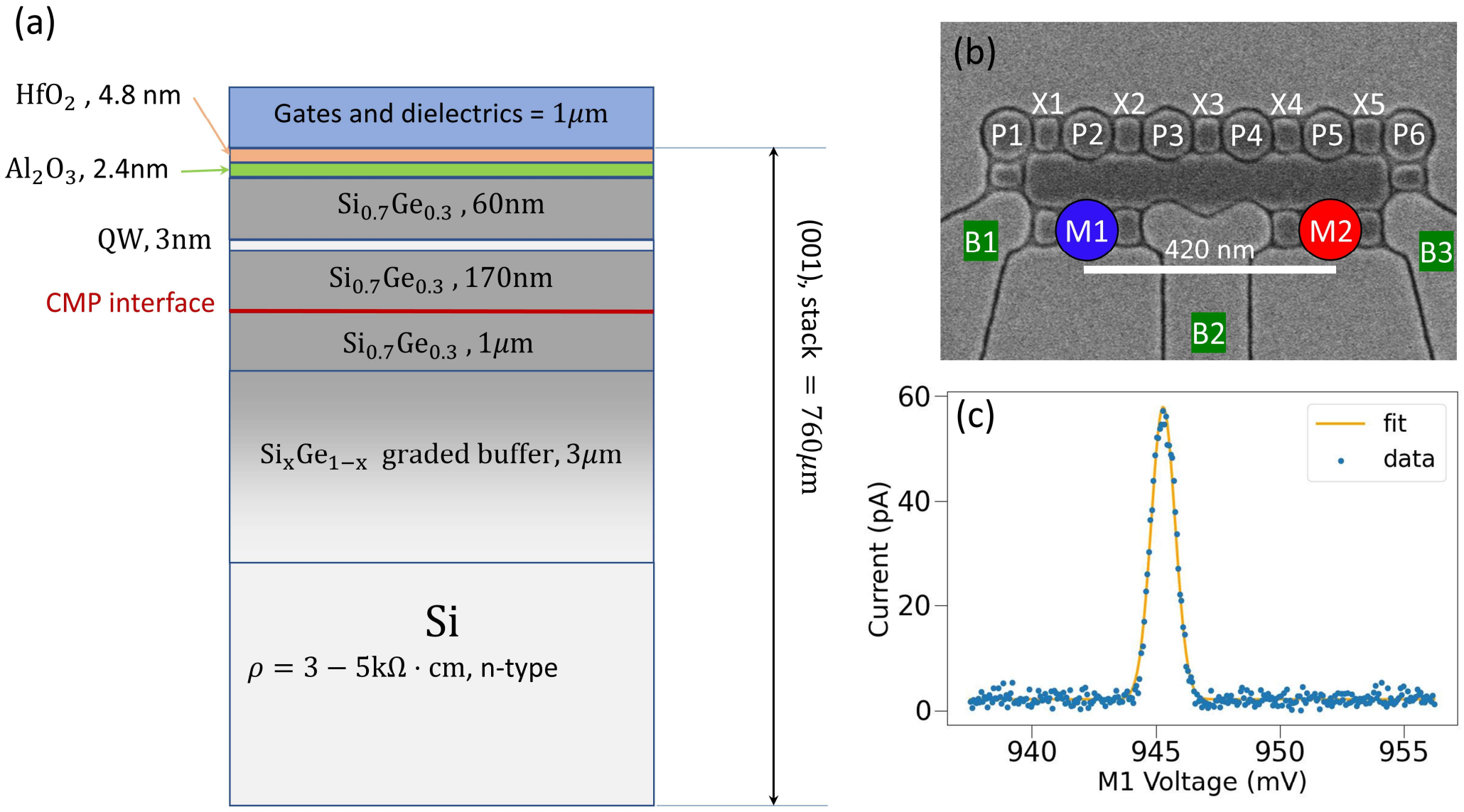

FIG. 1. (a) Illustration of the heterostructure stack of the device. Thicknesses are not to scale. (b) SEM image of a device similar to the one used in this work. M1/M2 are the plunger gates for the two dot charge sensors (DCS1 and 2, respectively), and B1/B2/B3 are the bath gates that form the electron reservoirs. Plungers and barrier gates for the linear qubit array are labeled by P and X. The scale bar is 420 nm. (c) Example fit of a Coulomb peak from a voltage sweep of M1.

## III. EXPERIMENTAL RESULTS

Figure 2(a) shows the sensor peak positions $V_{M1,2}^{\text{peak}}$ versus time as the device is irradiated. Before the radiation source is introduced at time 0, the device is relatively stable. Some shifts can be seen for $V_{M1}^{peak}$, which we attribute to settling of the charge distribution in the device after previous measurements involving voltage sweeps of large gates (field gates and bath gates). The device eventually stabilizes and no changes in peak position are observed for several hours before introducing the γ source. At time 0, the source is introduced at maximum fluence, and positive shifts in the peak positions are observed over a time period of about 10 hours, after which the effect saturates. We fit the data with $V_{\text{tot}}(1 - e^{-t/\tau})$ [31] from $t = 0$ to 117 hours, see the dashed lines in Fig. 2(a). Although the fit deviates from the data, we are able to extract a time constant $\tau \simeq 5$ hours and the total shift $V_{\text{tot}} \simeq 33$ mV and 34 mV for DCS1 and DCS2, respectively. A small, slow drift downwards is observed for $20 < t < 117$ hours. When the source is removed at 117 hours, the shift induced by the radiation persists for many hours. Similar behavior has been observed for other experiments with this device as well as with a similar device, as shown in the Supplemental Material [32] (see also references [33-48] therein). To reset the device, it is warmed to room temperature and then cooled back to the operating temperature. If the device is exposed to radiation again after this cycle, the peak positions shift by approximately the same voltage and saturate.

We attribute the shift to electron trapping, since negative charges increase the electrostatic QD potential, that, in turn, requires an increase (i.e., a positive shift) of $V_{M1,2}$ to compensate. According to this interpretation, the plateau reached at about $t = 20$ hours occurs when charge is no longer trapped near the sensors. The small downwards drift for $20 < t < 117$ may be caused by capture of holes, as discussed further in Supplemental Material.

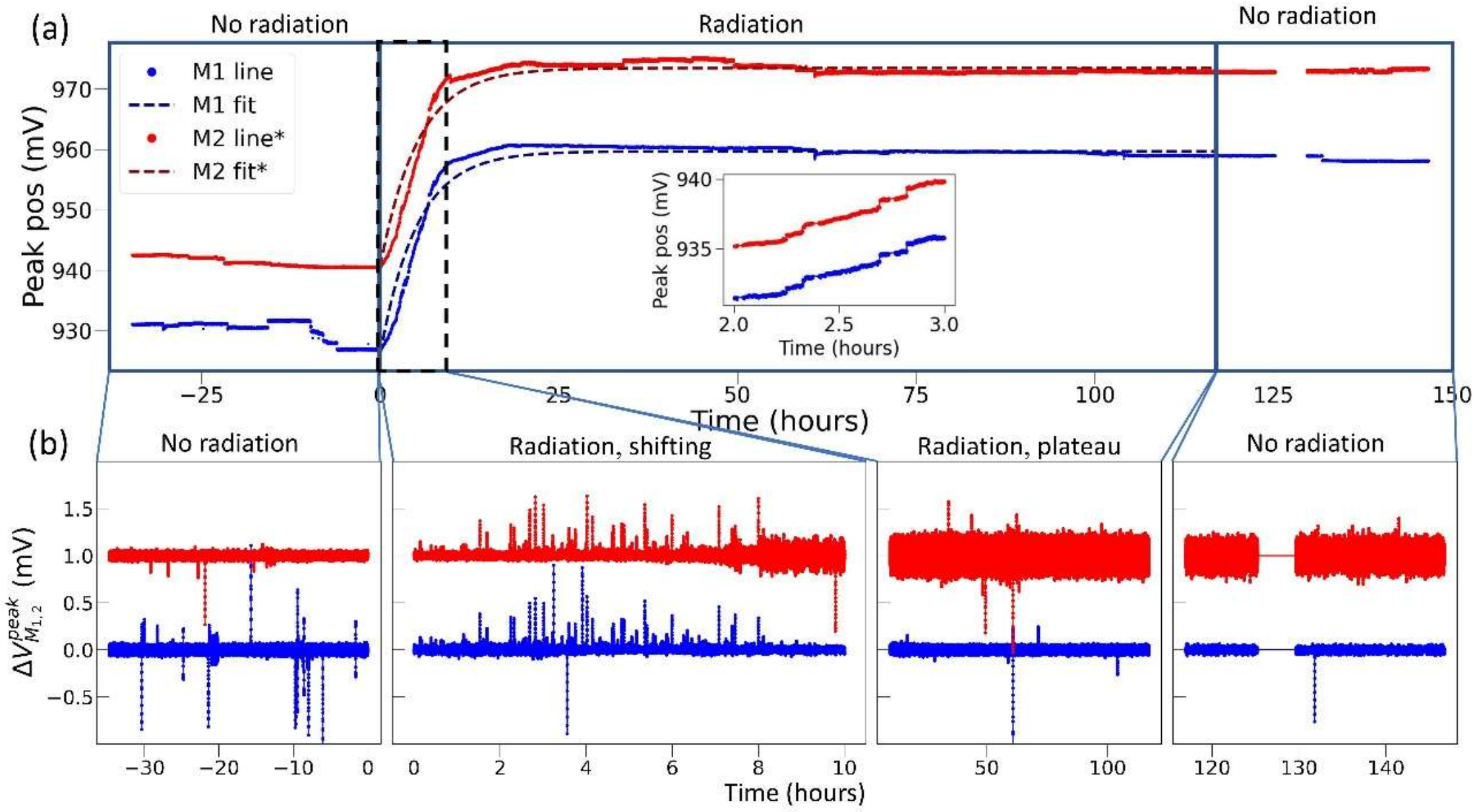

FIG. 2. Influence of radiation on $V_{M1,2}^{peak}$. (a) Experimental data and fits of peak positions before, during, and after irradiating the device with gamma radiation. The M2 data and fit are shifted down by 60 mV to more easily compare the behavior of the two sensors. (inset) Expanded view of a small portion of the rapid shift interval revealing multiple discrete jumps on both sensors. (b) Isolated discrete jumps, see text for method. A 1 mV rigid shift is introduced to M2 for easier comparison between the two sensors.

Next, we turn to jumps of Coulomb peaks. Zooming into hours 2-3 [see inset of Fig. 2(a)], many discrete jumps can be observed on both sensors. To better identify these jumps and reduce noise, a sliding window is applied to the peak shift data shown in Fig. 2(a). For each point, the average of the previous 10 points is subtracted from the average of the next 10 points, giving $\Delta V_{M1,2}^{\text{peak}}$. The resulting plots in Fig. 2FIG. *2*(b) show spikes at times when each of the jumps occur. We consider time correlations of these jumps. If jumps on the two sensors occur within 1 s of each other (given the 0.5 s delay between sensor sweeps and smoothing effect of the window), then we consider the jumps coincident and likely due to the same gamma impact event. The jump rate and coincidence fraction are strikingly different during different phases of the experiment (see Table 1).

Before introducing the source, few jumps are observed on either sensor peak. Using a conservative threshold of 0.16 mV to distinguish the jumps from the noise, there are 0.69 (0.14) jumps/hour on $V_{M1}^{\text{peak}}$ $(V_{M2}^{\text{peak}})$. These jumps are both up and down, and none of the jumps are coincident. After introducing the source (0 to ~7 hours), many positive jumps are observed on both sensors. Using the same 0.16 mV threshold, we count a rate of 3.64 (3.36) jumps/hour on $V_{M1}^{\text{peak}}$ $(V_{M2}^{\text{peak}})$ and find that 92% of these jumps are coincident.

After the device begins to saturate (~10 to 117.6 hours) very few jumps can be seen. The 0.16 mV threshold gives a rate of 0.046 counts/hour on $V_{M1}^{\text{peak}}$. Unfortunately, as $V_{M2}^{\text{peak}}$ shifts, its amplitude also strongly decreases, leading to too much noise to extract jump data. After the source is then removed at 117.6 hours, there are still very few jumps detected on $V_{M1}^{\text{peak}}$ (0.034 counts/hour).

Table I. Summary of sensor-peak jump analysis. After 10 hours of irradiation, $V_{M2}^{\text{peak}}$ became too noisy to extract jump data.

| | No radiation<br>$t < 0$<br>(counts / hour) | radiation, shifting<br>$0 < t < 7.15$<br>(counts / hour) | radiation, plateau<br>$10 < t < 117.6$<br>(counts / hour) | No radiation<br>$t > 117.6$<br>(counts / hour) |
| --- | --- | --- | --- | --- |
| $\lvert\Delta V_{M1}^{\text{peak}}\rvert > 0.16\text{mV}$ | 0.69 | 3.64 | 0.046 | 0.034 |
| $\lvert\Delta V_{M2}^{\text{peak}}\rvert > 0.16\text{mV}$ | 0.14 | 3.36 | $V_{M2}^{\text{peak}}$ too noisy | |
| Coincidence # | 0 | 3.22 | | |
| % of coincidences | 0% | 92% | | |

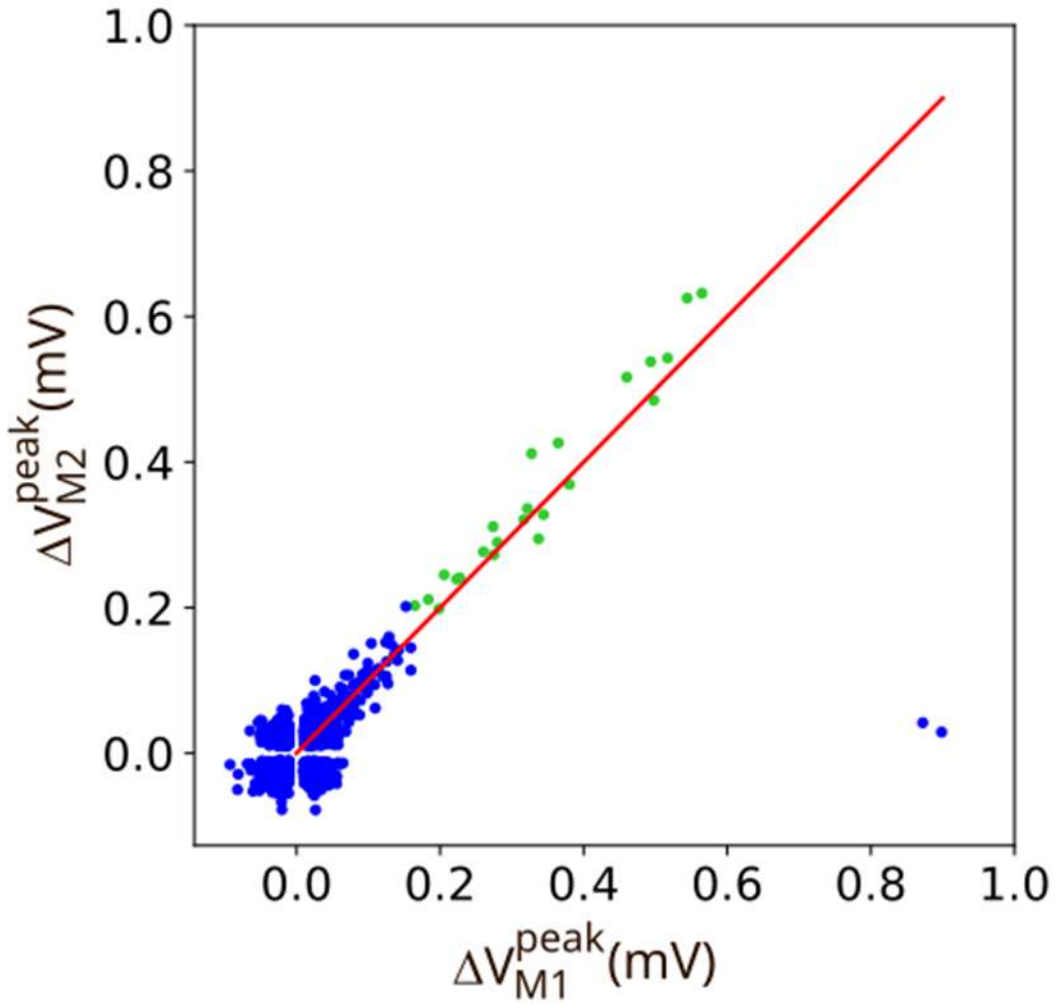

FIG. 3. Plot of correlated jump amplitudes $\Delta V_{M1}^{peak}$ and $\Delta V_{M2}^{peak}$ during $0 < t < 7.15$ hour. The green points show jump events that exceed the 0.16 mV threshold, and blue points show events where at least one jump is below this threshold. The red line is a guide to the eye, corresponding to $\Delta V_{M1}^{peak} = \Delta V_{M2}^{peak}$.

Further examination of the jumps while the sensors are shifting shows that the jump *amplitudes* are also highly correlated. Figure 3 plots the jump amplitudes $\Delta V_{M2}^{\text{peak}}$ vs $\Delta V_{M1}^{\text{peak}}$ for all jumps larger than 0.01 mV occurring within 1 s of each other. Very small jumps of less than 0.05 mV can be attributed to noise and result in a dense cluster surrounding the origin. When a large jump is observed on one sensor, in most cases a similar amplitude jump is also found on the other. We argue in Sec. IV B that these large jumps cannot be caused by single charges getting trapped near the DCS, but are rather from bursts of charge getting trapped further away.

## IV. SIMULATIONS

In this section, we present simulations of particle dynamics and electrostatics to develop an interpretation of the observed charge trapping occurring within our SLEDGE spin-qubit device. Ionizing radiation generates electrons ($e^-$) and holes ($h^+$) in the conduction and valence bands, respectively. These carriers then propagate through the lattice, losing energy through processes such as intervalley scattering. Ultimately, the carriers may recombine, escape through a biased contact or reservoir, or become trapped. Because of the indirect band structure and the high purity of the material, we expect both band-to-band and trap-assisted recombination times to be long [49]. Consequently, a large fraction of radiation-generated carriers is expected to be available for trapping, with a subset trapped near the charge sensors. In the following subsections, we present simulations of the electron flux entering the upper part of the device stack and of the discrete jumps of sensor peaks. These calculations are used to identify the region of the device in which radiation-generated carriers are most likely to become trapped and thereby produce the observed shifts of charge sensor peaks.

## A. Monte Carlo simulations of electron flux

Energy deposited in the silicon substrate is modeled using the radiation transport software package Geant4 V10.7.4, which provides a Monte-Carlo description of the interaction of the primary 0.662 MeV gamma beam with the substrate material. Thus, the chip is approximated as a $1.8 \times 1.3 \times 0.761$ mm rectangular parallelepiped of silicon, with its orientation in the experimental set-up shown in the Supplemental Material. It is impractical to encode all parts of the refrigerator and the cold finger holding the chip into simulation. Instead, we have chosen to implement (i) the parts that may deflect the gammas moving along the direct line from source to chip and (ii) the larger parts that are near the chip that may deflect gammas into the chip (contributing to the build-up factor).

The flux of $\gamma$ photons entering the chip, as simulated in Geant4, is 23 $\gamma$/s. Most of these $\gamma$'s do not interact with the chip. Electrons created by radiation in the fridge and then entering the chip create a sparser flux, 0.15 e/s, but most of them deposit ionizing energy.

Figure 4(a) shows the simulated spectrum of energy deposits in the chip. A single deposit is defined as an interaction caused by a single gamma-emission event. Two features of the spectrum are worth noting. First, it is significantly affected by the presence of the modeled refrigerator parts. Second, the deposit spectrum has a long tail, so its average, $\simeq 0.133$ MeV (standard error $\sim 10^{-3}$ MeV), by itself is not sufficient to quantify the variability of deposits and the resulting electron-hole clouds.

Generation, transport, and elimination of $e^-/h^+$ charge carriers were simulated using G4CMP V09-04-00. Most carriers are generated indirectly by Compton scattering of gammas. Other primary processes, such as the photoelectric effect, were found to occur with negligible frequency. Each Compton electron induces a cascade of carriers, phonons and plasmons [50]. The crystallographic orientation of Si, necessary for the G4CMP simulation, is indicated in Fig. 1(a).

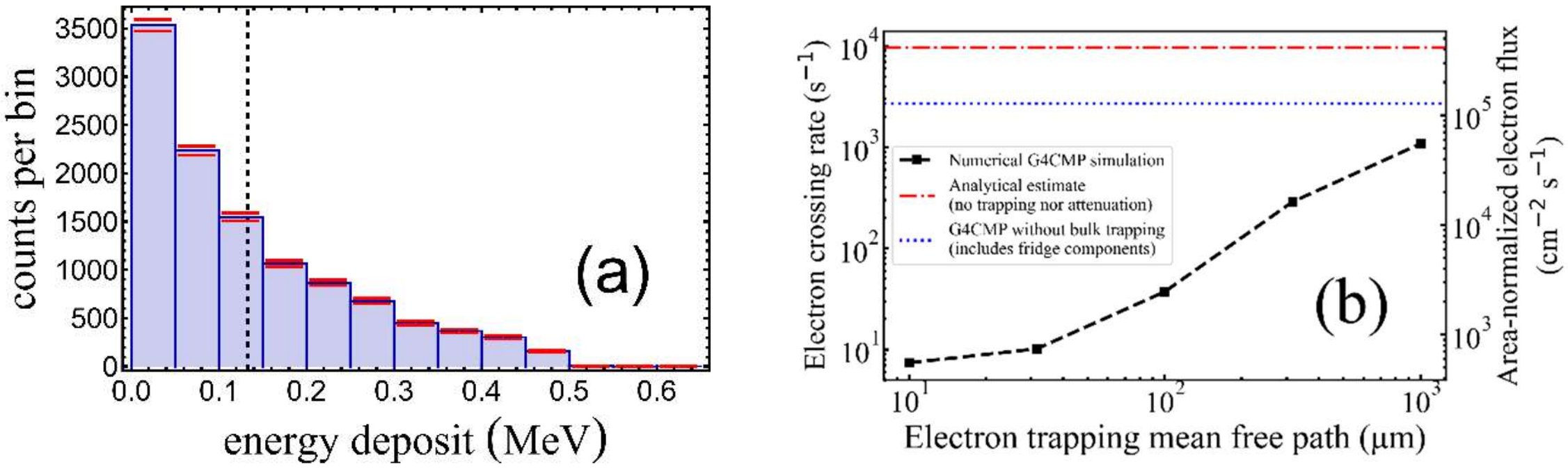

FIG. 4. (a) Ionizing-energy deposits in the Si chip computed with $2 \times 10^{11}$ gamma shots into the $4\pi$ solid angle. The bin width is 50 keV. The total number of deposits is 11222, corresponding to ca. 284 minutes of irradiation. The red error bars are calculated as square roots of each count. (b) Conduction-band-electron response, as computed using $10^7$ gamma shots per point, against a $1.8$ mm $\times$ $1.3$ mm Si substrate wall representing the interface with the SiGe buffer layer. The line between the gamma source and the chip is normal to the $1.8\ mm\ \times 0.761$ mm chip faces.

The total number of $e^-/h^+$ pairs, which are created and distributed along the Compton-electron track, is $N_{eh} = E_{\text{tot}}/\epsilon_{\text{eh}}(E_{\text{tot}})$, where $E_{\text{tot}}$ is the total deposited energy and $\epsilon_{\text{eh}}$ is the average $e^-/h^+$ pair-creation energy. In the high-energy limit ($E_{\text{tot}} > 50$ eV), $\epsilon_{\text{eh}}$ is constant at ~3.81 eV [51,52]. Subtracting from this the band-gap energy (assigned as 1.17 eV) and distributing equally to the $e^-$ and $h^+$, 1.32 eV was assigned to each particle as the initial kinetic energy in the simulation. The Fano factor and down-sampling energy were set to 0.15 and 100 eV, respectively. The average deposited energy computed by Geant4 for the G4CMP simulation was $\langle E_{\text{tot}} \rangle = 130$ keV, corresponding to generation of about $3.4 \times 10^4$ $e^-/h^+$ pairs. As explained above, the most salient of our experimental results can be explained by trapping of electrons. Hence, we will neglect holes in further discussion.

After initialization of their momenta and kinetic energies, electrons propagate until they either trap on a defect in the crystal with probability set by the trapping mean free path ($\lambda_e$) or encounter a boundary, where they are absorbed with 100% efficiency. They also lose their energy in intervalley and intravalley phonon scattering. The electron scattering length was set to 16.9 $\mu$m [51] and their effective masses were set to [0.91, 0.19, 0.19]. Phonons were not tracked in the simulation.

The drift electron crossing rate through the interface is obtained as $\dot{N} = R_\gamma C$, where $R_\gamma$ is the monoenergetic gamma emission rate, and $C$ is the crossing count normalized per gamma computed by G4CMP with the full geometry in place. The tally plane corresponds to a side face of the Si target having area $A = 1.8 \times 1.3 = 2.34$ mm$^2$. The area-normalized crossing flux, calculated as $\Phi = \dot{N}/A$, is shown in Fig. 4(b) as an average of $10^7$ gamma shots (into $4\pi$ solid angle) as a function of electron trapping mean free path, $\lambda_e$. The G4CMP result with no bulk trapping is consistent with an analytical electron flux estimate that does not include attenuation from the fridge components [blue and red lines in Fig. 4(b)]. The calculation of the analytical value is described in the Supplemental Material. The $\lambda_e$ is unknown for the present device, but, for reference, $\lambda_e = 300\ \mu\text{m}$ and $\lambda_e = 600\ \mu\text{m}$ were used to represent superconducting qubit device substrates in Refs. [3] and [54], respectively.

## B. Modelling of Discrete Jumps

In this subsection, we present simulations and interpretation of the nearly diagonal correlation between the discrete jumps presented in Fig. 3. Our experimental results and Geant4/G4CMP simulations suggest the following scenario: (i) a single energy deposit (“CB electron burst”) causes a single jump in the Coulomb-peak position, (ii) transient effects of the burst can be neglected, i.e., the total jump values $\Delta V_{M1,2}^{\text{peak}}$ are due to effectively instantaneous appearance of electrons at their final trapping positions and the corresponding change of electrostatic potential.

Two questions must be addressed in the simulation: the position of electron traps and the multiplicity of electrons causing a single jump.

First, we argue that events of capture of a single electron are unlikely to form the “diagonal” pattern in Fig. 3. We consider separately three planes as possible trap locations: the interface between the gate dielectric and the Si capping layer [60 nm above the upper wall of the Si QW, see Fig. 1(a)], the CMP interface, and a parallel plane at midpoint of the buffer layer ($2\ \mu\text{m}$ above the Si substrate). We take the last plane to represent an average position for capture within the graded buffer. Traps in the substrate are not considered in this subsection, as they are too far away to cause significant shifts. Further, we assume that the metallic gates above the QW form a continuous, infinite plane [55] that creates image charges in response to capture of electrons. To simulate the jumps, we calculate, at the position of both DCS QDs, the change of electrostatic potential energy due to a single electron, summing the direct Coulomb and the image-charge interaction. We place the charges on a square grid with a size and density sufficient to represent the full range of $\Delta V_{M1}^{\text{peak}}, \Delta V_{M2}^{\text{peak}}$ pairs of values. We then use a lever arm $\simeq 0.12$ eV/V to estimate $\Delta V_{M1,2}^{\text{peak}}$. The lever arm is determined experimentally by placing single electrons in qubit QDs. Fig. 5 shows the results, where each point corresponds to one electron capture, causing a single jump on DCS1 and DCS2. We only plot jumps satisfying a threshold $V_t$ , i.e., $\Delta V_{M1}^{\text{peak}}, \Delta V_{M2}^{\text{peak}} > V_t$ .

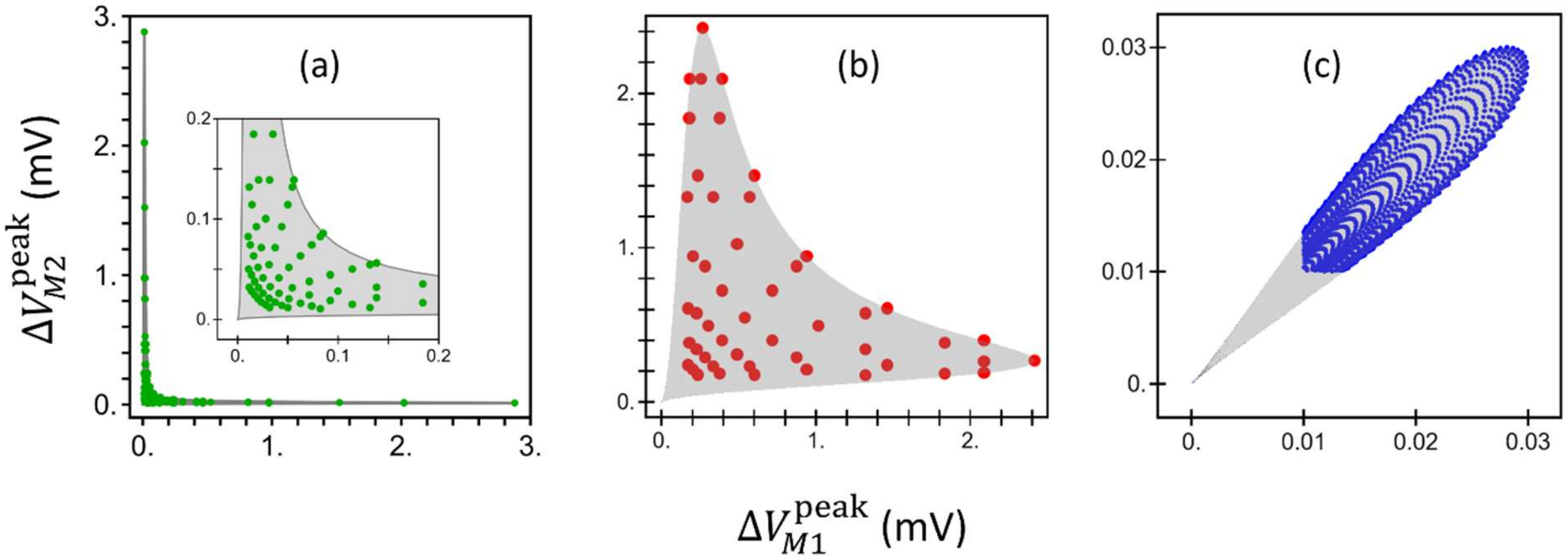

FIG. 5. Simulation of DCS-gate bias-jumps caused by single electrons. Electron capture at (a) interface of gate dielectric with Si cap, threshold $V_t = 0.01$ mV, (b) CMP interface, $V_t = 0.16$ mV, (c) midpoint of buffer layer, $V_t = 0.01$ mV. The gray areas show all possible loci of DCS1/DCS2 jumps for the given geometry without threshold ( $V_t = 0.$) Note that with $V_t = 0.16$ mV, used to analyze the experimental data, there would be no points in panels (a) and (c).

None of the single-electron simulations matches the experimental data in Fig. 3, indicating that most of the significant jumps are not due to single electrons. For the case of the gate dielectric [Fig. 5(a)], one of the DCS registers a large jump, if an electron is trapped very close. However, since the Coulomb interaction falls off rapidly due to screening from the image charge, the corresponding jump for the other DCS is much smaller. This effect is still present at the CMP layer [Fig. 5(b)], but the increased distance of this layer to the DCS QDs partially evens out the shifts $\Delta V_{M1,2}^{\text{peak}}$. There are jumps that are large on both sensors, but the overall distribution is not diagonal. Finally, in the buffer layer, Fig. 5(c), the single electrons are trapped relatively far away, so they induce nearly equal jumps in both DCS. However, the jump magnitude is never as large as observed experimentally, in fact both $\Delta V_{M1,2}^{\text{peak}} \sim 10\ \mu\text{V} \ll 0.16$ mV.

Next, we consider the possibility that each jump is created by many conduction-band electrons that are excited by a single radiation event, and then trapped simultaneously in the graded buffer. Given the geometry of the chip, we assume that all energy deposits (from gamma photons and delta electrons) happen in the substrate, below the buffer. Further, our simple simulation assumes that all electrons from one event are created within a ball of negligible radius, then propagate radially outwards without mutual interaction. The centers of the balls are chosen randomly (uniform distribution) within the volume of the substrate. All electrons, whose rectilinear trajectories enter the buffer region, are trapped at random heights in the 3-μm graded buffer, where we expect a large density of dislocations (we assume the top 1-μm layer, where the Ge content is kept constant, to have fewer dislocations). We assume that the dislocation traps are not saturated during the simulated interval. However, we use a triangular distribution of trapping probability, falling to zero at the top of the 3-μm layer. This is a simple model of a finite free path for trapping. Electrons that do not enter the graded buffer are assumed to recombine either in the substrate or at surfaces of the chip. Hole trapping in the buffer is neglected, as there are very few jumps with $\Delta V_{M1,2}^{\text{peak}} < 0$.

We simulate about $1.3 \times 10^4$ bursts, which is the estimated number that should occur in the substrate over 5.5 hours, based on Geant4 modeling. This length of time corresponds to the time period in Fig. 2(b) (from $t_0 \simeq 1.5$ hours, to $t_1 = 7.1$ hours, “radiation, shifting” panel) during which most of the prominent jumps occur. The number of electrons excited in each burst is given by the average energy deposit and the electron-hole yield (see Sec. IV A). We take into account that more than one burst can occur within one scanning period $T = 0.5$ s. Hence, in addition to the above spatial randomizations, we distribute the bursts pseudo-randomly in time and sum all $\Delta V_{M1}^{\text{peak}}$ occurring during the same scanning period, same for $\Delta V_{M2}^{\text{peak}}$. Performing multiple randomizations, we find $\Delta V_{M1,2}^{\text{peak}}$ maps that agree with the experiment much better than the above single-electron jumps. Figure 6 shows the result of one typical randomization.

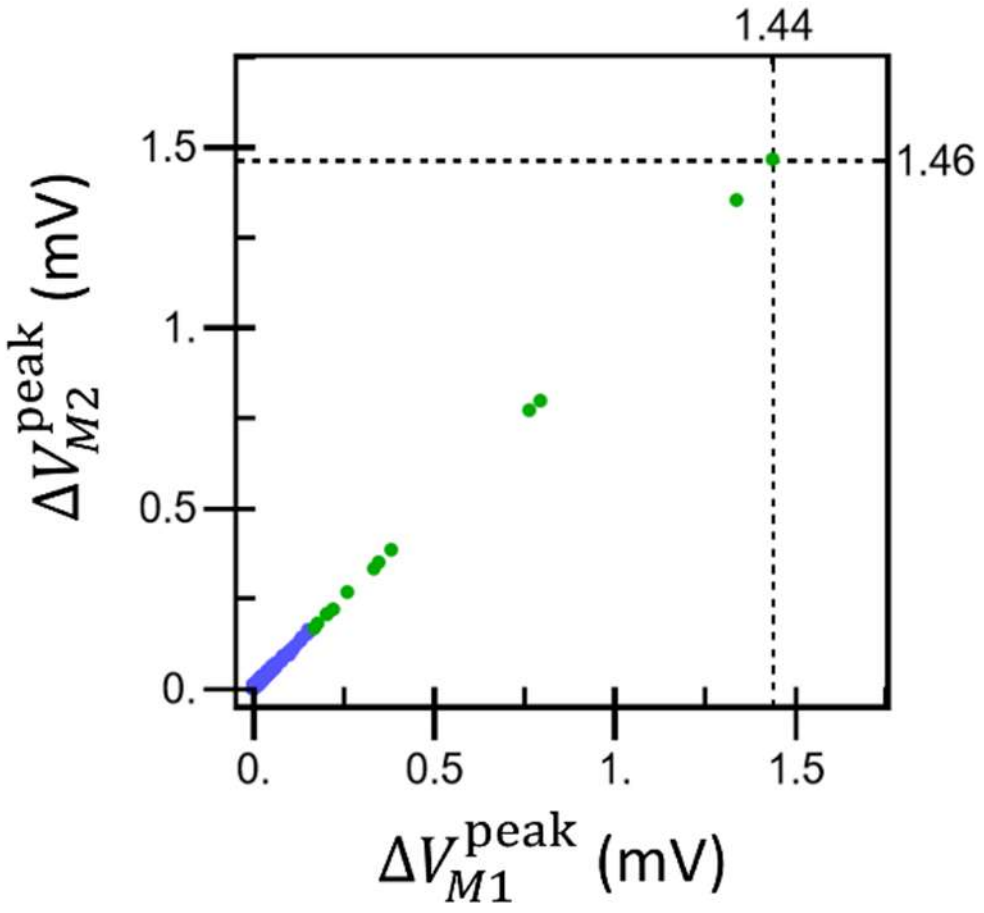

FIG. 6. Result of a simulation, assuming trapping of multiple ($\sim 10^4$) electrons per scattering event in the graded buffer. Green points show jumps where both $\Delta V_{M1}^{peak}$ *and* $\Delta V_{M2}^{peak} > 0.16$ mV, blue points are all the remaining jumps. The dashed lines indicate the largest jump.

Although all such randomizations produce the diagonal pattern, some of them give maximum jumps which are ca. 50% smaller or a few times larger than in the single experiment we analyzed. The above temporal sampling had negligible effect in all randomizations that we performed.

The sum of the simulated jumps of all sizes on a given DCS corresponds to the experimental peak-position shift during the $(t_0, t_1)$ interval. Note that most simulated bursts produce very small jumps (below 0.01 mV). Such jumps cannot be measured individually, but they contribute to the overall shift, both in the experiment and simulation. We obtain ca. 48 mV for most randomizations with a small deviation. This value should be compared to the 20-mV experimental shift in $(t_0, t_1)$. The disparity is to be expected, given the simplicity of our model and the experimental unknowns, such as spatial distribution of traps and the exact flux of CB electrons. The latter may be reduced by trapping in the substrate, see Fig. 4(b), neglected in this model. Bias on the device gates may have a significant influence on trapping, but a larger simulation framework will be required to quantify this effect. From the same randomizations, we calculate the density of electrons trapped in the graded buffer in $(t_0, t_1)$: $\rho \simeq 1.6 \times 10^{13}/\text{cm}^3$. Rough estimates on traps associated with buffer dislocations give $\sim 10^{15}$ traps/$\text{cm}^3$ [56], so we expect that the observed saturation of shift is due to electrostatic effects [31] as opposed to filling available traps. Interpreting the dynamics of the shift, which are more complex than a simple exponential [see Fig. 2(a)], will require additional experiments and modeling.

# V. CONCLUSION

Gamma radiation induces significant shifts in the DCS peaks that are consistent with bursts of electrons trapped near the sensors. We expect holes are less likely to be trapped in that region, due to the positive voltages applied to the gates and smaller trapping cross section than that of electrons [57], but further work should be done to clarify this behavior. The shifts saturate after about 30 mV and remain at the saturated value for at least days after the radiation source is removed. There are many discrete jumps in the DCS peaks that contribute to the overall shifts. Based on the highly correlated amplitudes of the jumps, the relevant traps appear to be located in the graded buffer, which is expected to have a high density of dislocations. While traps are certainly present elsewhere, it may be that most electrons are trapped in the buffer before reaching the CMP interface or gate oxide. This will likely not be the case for SiMOS devices [20] which do not have the SiGe heterostructure including the dislocation network in the buffer. On the other hand, dislocations are also reported in the graded layer of SiGe heterostructures where the quantum well is formed from Ge rather than Si [58]. Given that gamma-induced bursts of carriers are expected to fill traps over a wide area, we expect potential shifts to occur simultaneously over wide areas of quantum dot devices. Shifts in the potential will not only cause sensor drift, but may affect gate pulse calibration, Pauli spin blockade windows, and operating points for initialization. While periodic recalibration will likely eliminate problems from slow drift in the potential landscape, the significant, sudden jumps may pose a more serious problem in the same way that bursts of phonons induce widespread errors for superconducting qubits. In this work, we observe one clear difference with respect to the latter system: the shifts in potential saturate, after which the frequency of jumps is far lower. This gives significant hope that devices can be “pre-saturated” or otherwise shielded to prevent these jumps from occurring.

## Acknowledgments

The authors acknowledge Anthony Sigillito for providing the homebuilt cryogenic amplifiers used for charge sensor measurements, Michael Kelsey for providing information about Geant4/G4CMP, Jacob Boyer for helpful information on dislocations in SiGe, and Michael Wolfe for useful discussions. We also thank Radiation Facilities of University of Maryland, College Park, for making the radioactive source available and for verification of some Geant4 calculations by Luke Gilde using the MCNP code.

# Supplemental Material

# Highly correlated charge jumps in gamma-irradiated semiconductor quantum devices

J. J. Lou[1], R. M. Oszwaldowski[2], A. R. Mills[2], E. Acuna[3], M. D. Reed[3], J. J. Lutz[4], S. Misra[4], W. Mengesha[5], P. A. Sharma[4], D. R. Luhman[4], R. M. Jock[4], and S. G. Carter[2]

[1]University of Maryland, College Park, MD 20742
[2]Laboratory for Physical Sciences, College Park, MD 20740
[3]HRL Laboratories, LLC, 3011 Malibu Canyon Road, Malibu, California 90265, USA
[4]Sandia National Laboratories, PO Box 5800, Albuquerque, New Mexico, 87185, USA
[5]Sandia National Laboratories, PO Box 969, Livermore, California, 94550, USA

## Additional data on radiation-induced sensor shifts

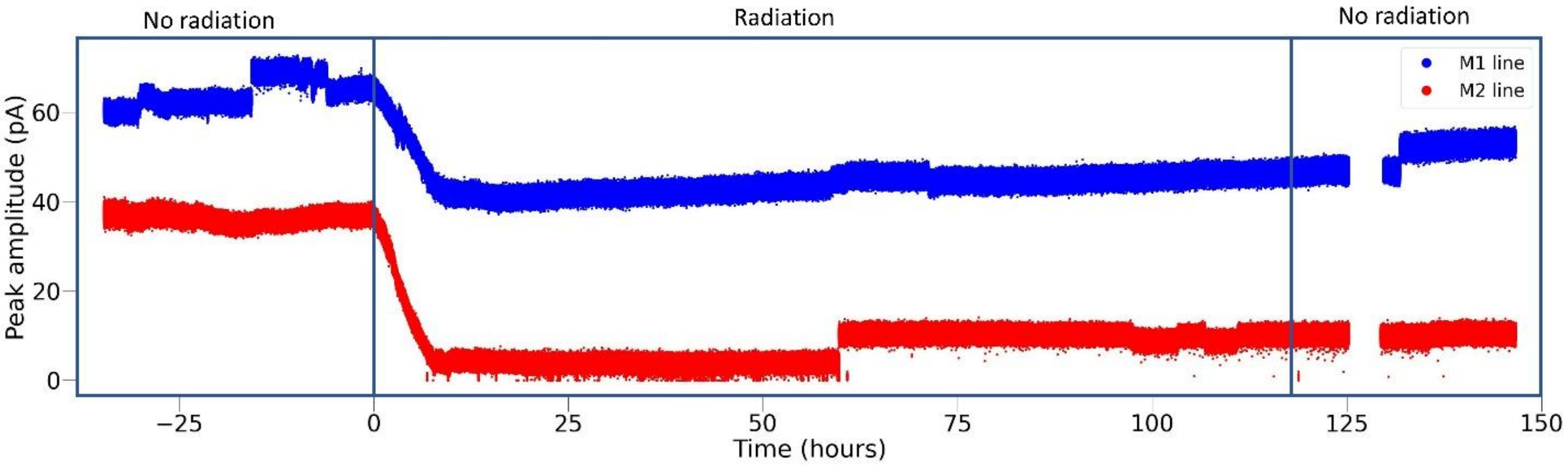

FIG. S1. Peak amplitude vs time for the sensor drift experiment discussed in the main text

FIG. S1 shows the sensor peak amplitudes vs time during the experiment discussed in the main text. As the peaks shift up in voltage from $t = 0$ hr to $t \simeq 10$ hr, the amplitude also steadily decreases. This supports the idea that the shift is global and affects all the gates of the device. More precisely, we expect trapped charges in the graded buffer not only increase the potential of the sensor dots but also increase the potential barriers between the sensor dots and the reservoirs. This causes a decrease in the current going through the DCS, reducing the amplitudes of the sensor peaks.

We note that the reduction in peak height is different for the two sensor peaks, perhaps due to different initial barrier heights, and the increased noise seen on M2 at $t \simeq 8$ hr is attributed to the very weak peak amplitude, which leads to higher uncertainty in the fitted sensor peaks positions $V_{M2}^{\text{peak}}$.

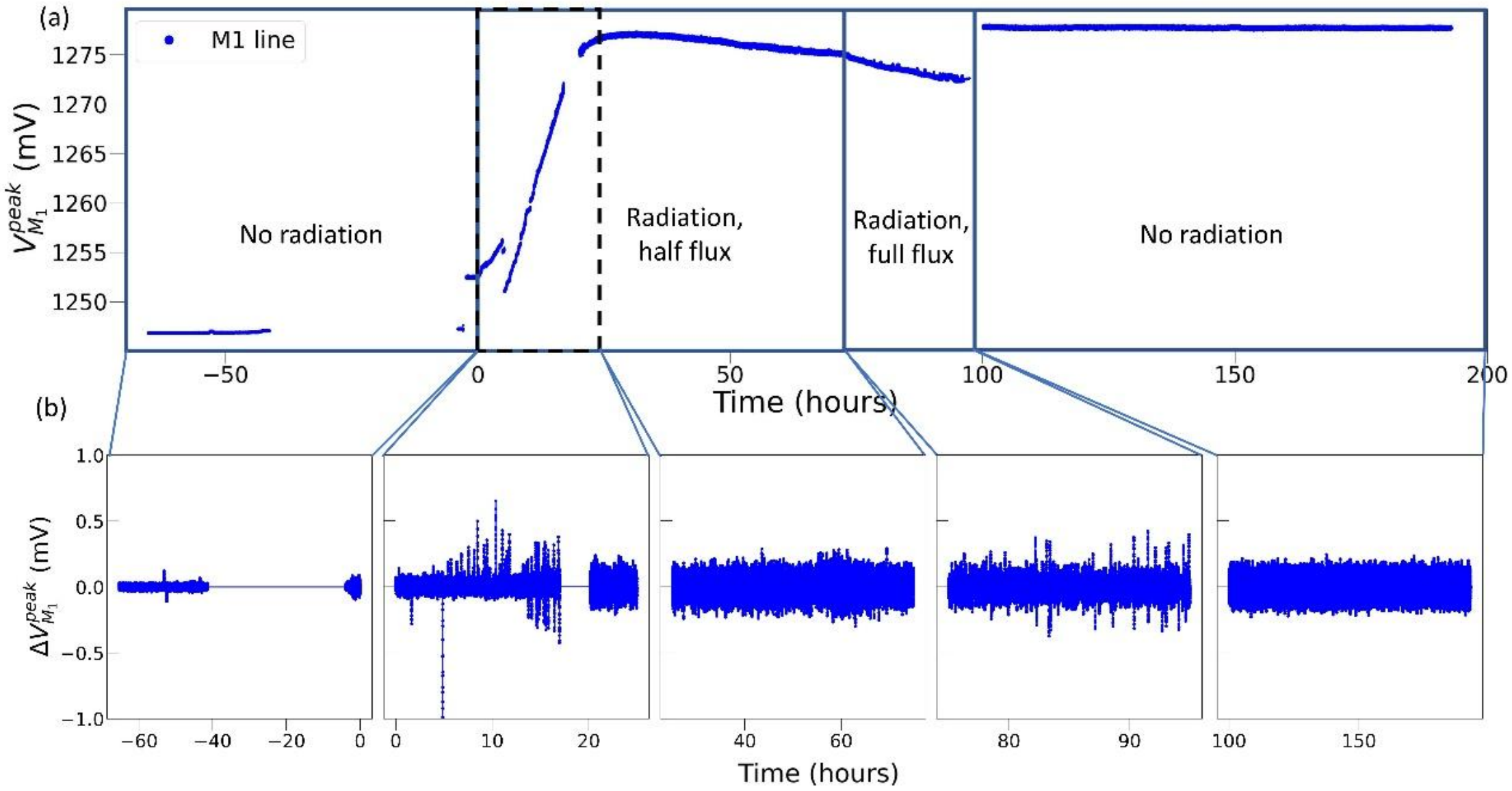

FIG. S2. (a) Sensor peak shift and (b) sensor jumps for Device B. Before t = 0 hr, the sensor peaks are measured every 4 s. Starting from t = 0 hr, the sensor peaks are measured every 2 s.

FIG. S2 displays data taken on a different SLEDGE device (labeled Device B) with the same pitches and layer thicknesses as the device described in the main text but with square gates instead of circular. In this experiment, the flux is initially roughly half of that used in the experiments described in the main text (Sec. IV A). The Cs-137 source is moved away from the device by $\sqrt{2}$ times the initial distance. Additionally, only DCS1 is measured every 2 seconds with 150-point voltage sweeps. The peak shift in Fig. S2(a) has the same qualitative shape as the data in Fig. 2, with an initial rise and eventual saturation of the device. However, there are a number of differences. First, there is a jump in $V_{M1}^{\text{peak}}$ soon before radiation exposure for unknown reasons. Second, there is a large negative jump of about 5 mV after a few hours of exposure, which is not understood. Finally, there is a negative drift in $V_{M1}^{\text{peak}}$, starting after ~25 hr. It is stronger than that observed for Device A in the main text. This drift down is then accelerated when the $\gamma$ flux is increased to full, suggesting that it is a radiation-induced effect. We attribute this behavior to the filling of hole traps in the device that seems to occur on a different timescale than for electron traps. Further studies are needed to better understand this behavior.

At about 100 hr, additional experiments unrelated to the DCS were performed that involved QDs in the 1×6 array, and the source was removed. After which, $V_{M1}^{\text{peak}}$ had shifted up for unknown reasons. With the source removed, the sensor peak stayed constant for about 4 days. Jumps in the peak, $\Delta V_{M1}^{\text{peak}}$, plotted in FIG. S2(b), show a similar pattern from $t = 0$ to $t = 12$ hr of almost entirely positive jumps that are small and infrequent initially, then increase in size and frequency. An increase in noise in $\Delta V_{M1}^{\text{peak}}$ past $t = 12$ hr make analysis difficult past this time.

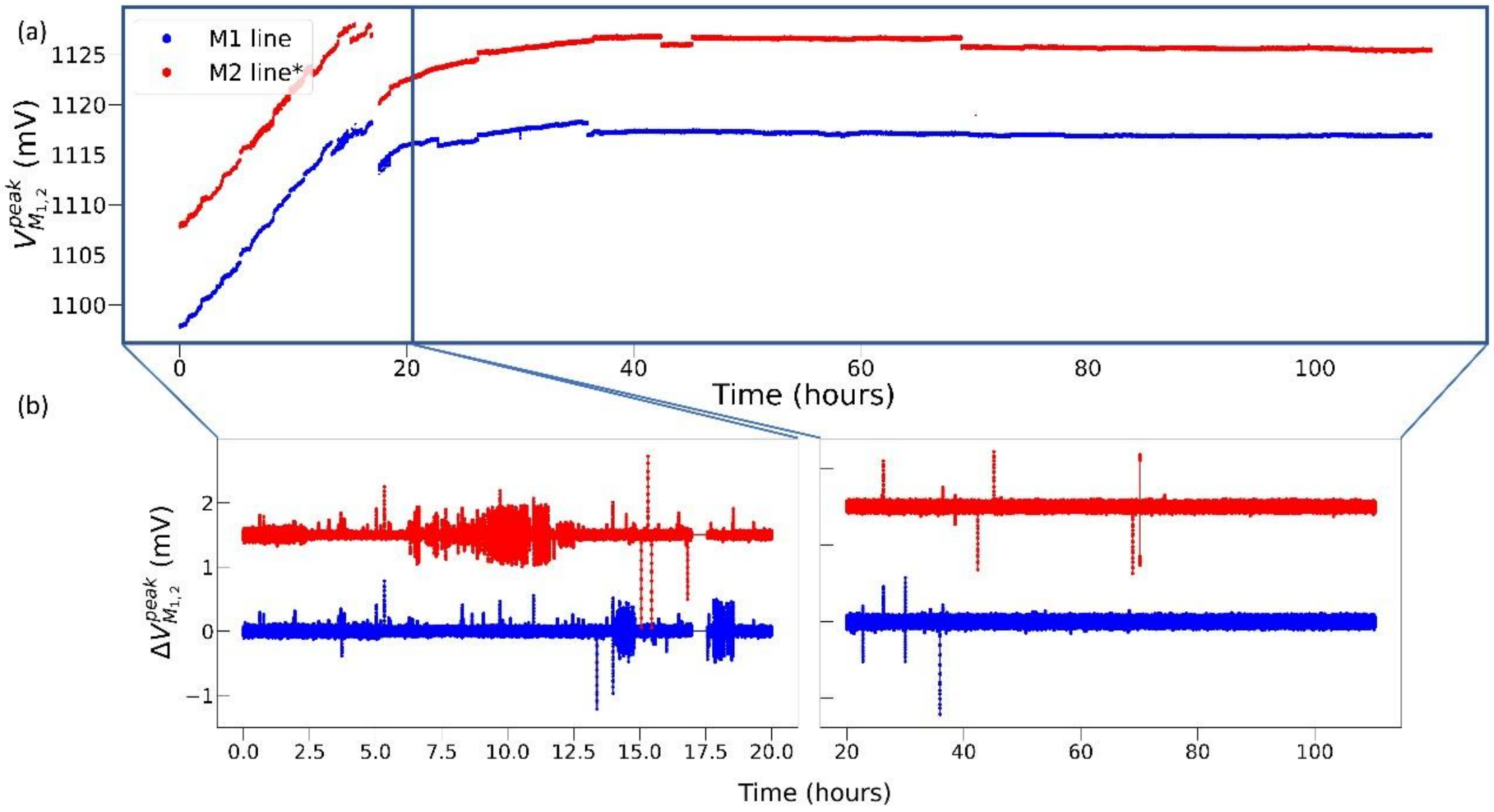

FIG. S3. (a) Sensor peak shift and (b) sensor jumps for Device A during a similar experiment as that described in the main text.

FIG. S3 plots the results of a second sensor shift experiment for Device A, which is the same device used in the experiments described in the main text. The device is irradiated during the entire time period shown at half the flux used in the main text, as described above. This experiment shows similar behavior as in Fig. 2, but also maintains low noise in both peak positions during the saturated regime. The device had been warmed up to room temperature and cooled down again in between sensor shift experiments. Before $t = 0$, the device had already been exposed to radiation from measurements beyond the scope of this paper. Thus, both $V_{M1}^{\text{peak}}$ and $V_{M2}^{\text{peak}}$ shift up about 20 mV, less than observed in the main text. During this shift shown in Fig. S3(a), the peak amplitudes decrease (not shown), giving noisier data. At $t = 18$ hr, the DCS were both re-tuned to obtain better signal, also resulting in a jump in both $V_{M1}$ and $V_{M2}$. Processing the data to reveal jump events [Fig. S3(b)], as described in Section III of the main text, reveals that there are very few jump events occurring past this point and confirms that there are no further correlated jumps once the device has been fully saturated.

## Details of refrigerator geometry simulated in Geant4

The frequency and size of bursts of conduction-band electrons excited by radiation in our experiment are determined by the rate of energy deposits (Compton scattering is the primary energy deposition mechanism for 662 keV gamma irradiation in silicon) and their energy spectrum. The rate and the spectrum depend on the objects between the radiation source and the Si chip hosting our SLEDGE device. Since we have not been able to measure these quantities, we simulated the deposits in Geant4. This required encoding the geometry of the LD-400 Bluefors dilution fridge. We built a simplified model, that contains only the refrigerator parts that we deemed relatively important, i.e., most of the parts that deflect gammas emitted towards the chip (attenuation), as well as the larger parts that can deflect, towards the chip, those gammas that would miss it otherwise. We simplified the shape of the Cs source encapsulation as well. Approximate geometries are often used in Monte Carlo simulations and do not lead to large discrepancies with measurements if designed carefully (see e.g., [1,2,3,4]). Converting a full CAD specification of the refrigerator, with assignment of material to each part, to a file format readable by Geant4 would be time consuming and might lead to longer simulation times [5]. Hence, our geometry consists of native Geant4 shapes only. Since details of curvature are unlikely to significantly change the energy deposit, we simplified the real shape of some objects, such as the OVC bottom or the PCB cover.

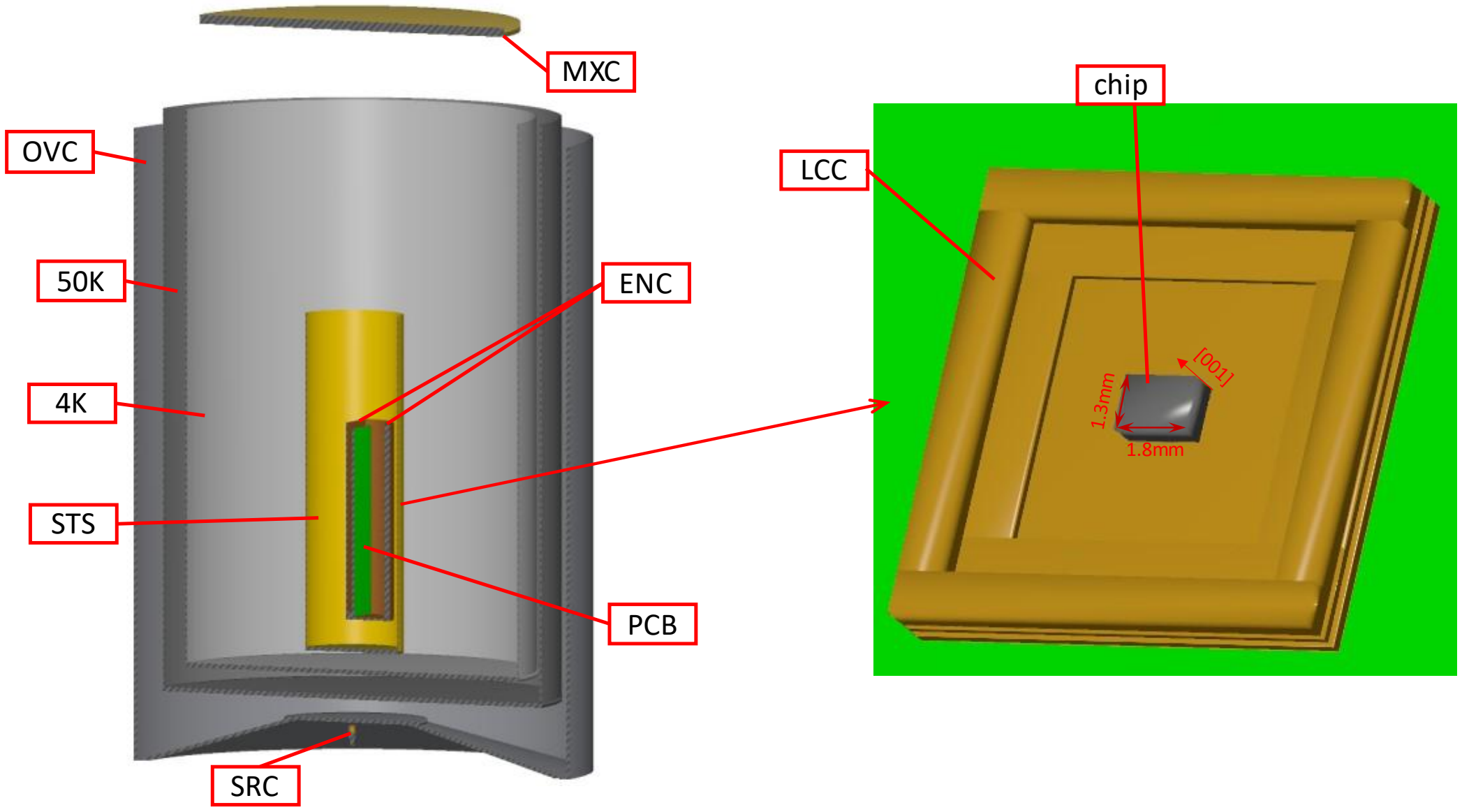

FIG. S4. Components of the dilution refrigerator used in Geant4 modeling. (Left) MXC - mixing chamber plate, OVC - outer vacuum can, 50K/4K - inner cans, STS - still shield, PCB - printed circuit board, ENC - enclosure of PCB, SRC - source encapsulation. (Right) LCC – leadless chip carrier. The chip is mounted on the side of PCB that faces the flat bottom of ENC; hence it is not visible in the left panel.

We neglected all parts placed on the printed circuit board, except for the chip and the leadless chip carrier. The geometry of both parts was simplified by using simple block components (rectangular parallelepipeds) [6].

## Estimate of flux of conduction-band electrons due to ionizing radiation

We estimate the flux of conduction-band electrons onto the graded buffer using a simple model that assumes no attenuation. Given the effective gamma emission rate of $1.17 \times 10^7$ $s^{-1}$, we first obtain the fraction $\nu$ of isotropically emitted gammas intercepted by the substrate. From the solid angle $\Omega$ subtended by the lower face of the chip’s substrate: $\nu = \frac{\Omega}{4\pi} \simeq L_x L_y/(4\pi d^2) = 2.17 \times 10^{-6}$, where $L_x \simeq 0.76$ mm, $L_y = 1.8$ mm, $d \simeq 223$ mm. This corresponds to an incident gamma rate of $25.5\ \mathrm{s}^{-1}$ on the substrate. Using the gamma energy 0.6617 MeV, the chip extent along (non-scattered) gamma trajectory $L_z = 1.3$ mm, the Si mass energy absorption coefficient ($2.93 \times 10^{-2}$ $cm^2/g$, [7]) and density (2.33 $g/cm^3$), we estimate a rate of energy absorption of 0.149 MeV/s. Taking 3.81 eV as the energy required to create an electron/hole pair, this corresponds to a generated conduction-band electron flux of $\Phi_{\mathrm{tot}} \simeq$ $1.67 \times 10^6 \mathrm{cm}^{-2}\mathrm{s}^{-1}$ , that reaches the inner faces of the $L_x \times L_y \times L_z$ parallelepiped (electron trapping and recombination are neglected). To obtain the flux onto the interface with the graded buffer (one of the $L_y \times L_z$ faces), we simply multiply $\Phi_{\mathrm{tot}}$ by the geometric fraction $f = \frac{L_y L_z}{2(L_x L_y + L_x L_z + L_y L_z)} \simeq 0.250$, yielding an estimated surface charge flux of $\simeq 4.18 \times 10^5$ $cm^{-2}s^{-1}$, see the red line in Fig. 4b of the main text.

## Band structure diagrams during cooldown and irradiation

We now consider how the band diagram of the SLEDGE device changes during cooldown and under subsequent irradiation, as shown in FIG. S5. The following model is intended as a starting point for modeling radiation effects on the band diagram, in part to build intuition for the physical processes involved. Further work is required to quantitatively model the system and ensure consistency with the experimental results. The band structure diagram is modeled for a simplified version of the device structure, shown in FIG. S5(a), with a single 2 μm-wide gate. Assuming a slow cooldown with the gate and contacts grounded, the Fermi energy near the semiconductor/oxide interface of the semiconductor will be determined by the metal work function and fixed charge in the oxide. The initial charge state of the dopants and traps is established during cooldown, and then it freezes out before reaching base temperature (~10 mK for our fridge).

A donor concentration of $10^{12}$ $cm^{-3}$ is estimated for the n-type substrate, based on the resistivity. No doping is assumed for the layers above the graded buffer. Dislocations in the graded buffer are expected to give rise to both donor-like and acceptor-like traps [8]. To estimate the defect density in the graded buffer, we note that a past study of the graded buffer using deep level transient spectroscopy found a density of traps proportional to the density of threading dislocations density [9], which relax the strain from lattice mismatch. Assuming full relaxation of the 1.2% $Si_{0.7}Ge_{0.3}/Si$ lattice mismatch by 60° misfit dislocations, the misfit dislocation line density is $6 \times 10^5 \ \mathrm{cm}^{-1}$ per $\langle 110 \rangle$ direction [10]. For two orthogonal arrays spread out uniformly over the 3 µm graded region, this corresponds to 4 x $10^9$ cm of dislocation line length per $cm^3$. There is no concrete measurement of the trap density per micron of dislocation line for graded buffers. We assume a number ten times larger than for plain silicon - 20 traps per micron of dislocation line [11]. This puts the volume trap density at $10^{15}$ $cm^{-3}$, which is comprised of both hole and electron traps [12].

At room temperature, thermal energy is sufficient to place the Fermi level for the lightly doped n-type substrate slightly above mid-gap but significantly below the conduction band edge. On cooling, the Fermi level in the substrate will approach the donor level. The Fermi level at the semiconductor-oxide interface lies roughly in the middle of the bandgap, and so the Fermi level in the graded buffer and substrate will generally sweep through values between mid-gap and close to the conduction band edge with position. Taking the acceptor-like traps to have energies below mid-gap means they will be occupied and carry a negative charge. Taking the donor-like traps to have energies above mid-gap means they can either be unoccupied and positively ionized or occupied and electrically neutral. Assuming the density of donor-like traps is higher than the acceptor-like traps, this makes the graded buffer positively charged where the Fermi energy is well below the deep donor-like trap level and negatively charged where it is well above the donor-like trap level. On further cooling, as charge capture and emission between the defect level and a band slows down, the relevant defects freeze out, and, eventually, the bulk of the sample loses contact with a charge reservoir. This locks in the charge configuration. As shown in FIG. S5(b), this leaves a small sheet of positive charge from unoccupied donors above the Fermi energy at the top of the silicon substrate, a small sheet of negative charge at the bottom of the graded buffer from negatively charged traps, and a small sheet of positive charge at the top of the graded buffer from positively charged traps.

The threshold voltage, a conceptually useful proxy for the peak shift of the device, will change when ionizing radiation injects electron-hole pairs. As shown in FIG. S5(c), after initial cooling, applying a positive gate voltage moves the bands downward in energy until the quantum well matches the Fermi energy, at which point it will accumulate charge because it is in contact with a charge reservoir - the source and drain contacts. Applying larger positive voltage on the gate relative to the grounded source/drain contacts mostly bends the bands only between the quantum well and the gate, with the accumulated charge in the quantum well partially shielding the bulk from the gate. Irradiating the sample changes the threshold voltage. The processes available to the radiation-induced flux of electron-hole pairs were discussed in Sect. 4(a). Most of the semiconductor will see some flux of both electrons and holes, but the correlated jump amplitudes modeled in Section 4b suggest that the peak voltage shifts come from charge trapping in the graded buffer. Since trapping cross sections are much larger for Coulomb-attractive cases [13], charged defects will neutralize. Ultimately the trapping processes will reduce the initial band bending, as shown in FIG. S5(d). The remaining band bending comes from the degenerately doped source and drain contacts, which are attached to grounded charge reservoirs.

The radiation-induced neutralization of the charge configuration in the graded buffer and substrate changes the threshold voltage. We estimate their relative contributions by calculating how much the electric field generated by the charge in both locations changes the potential energy at the quantum well. Here, we will use analytical expressions to make the functional dependence of the threshold shift on different variables clear, as there are a wide range of potentially appropriate parameter values. For the TiN gate, we assume the Fermi energy at the semiconductor-oxide interface is 0.55 eV below the conduction band. We assume that the donor-like trap level is 0.3 eV above mid-gap, and the acceptor-like trap level is 0.3 eV below mid-gap. At the top of the graded buffer, the donors will be positively charged and the acceptors negatively charged. We assume the donor traps ($2 \times 10^{15} \text{cm}^{-3}$) outnumber the acceptor traps ($10^{15} \text{ cm}^{-3}$).

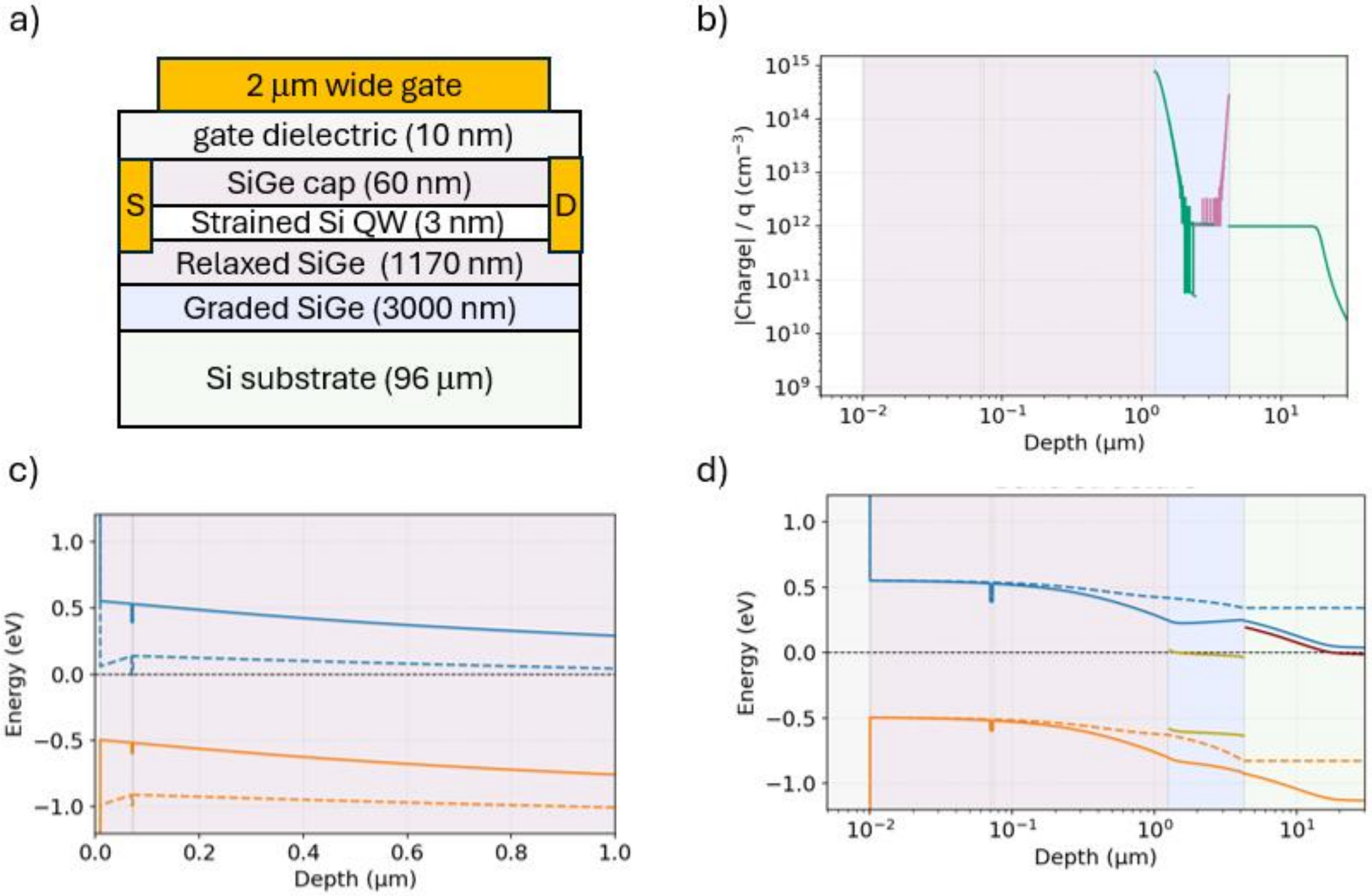

FIG. S5. Band structure diagrams of the device illustrated in part (a). The $HfO_2/Al_2O_3$ dielectric is shown in light grey, the strained Si quantum well is at a depth of 60 nm from the oxide-SiGe interface, there is a 1.17 μm relaxed $Si_{0.7}Ge_{0.3}$ buffer (red), and a 3 μm graded buffer grown (blue) on a lightly n-type Si substrate (green). (b) This is the calculated charge distribution at 120 K, which gets frozen in as the donors and traps lose contact with a charge reservoir. Positive charge is shown in green, and negative charge in purple. (c) This is the calculated band structure at 20 K, at zero gate bias (solid) and 0.5 V gate bias (dashed). (d) This is the band diagram at 20 K, showing the bands bending due to the energy levels of the traps in the graded buffer and the donors in the substrate (solid), and straightening out after neutralization of the charge in the graded buffer and the substrate (dashed). The golden lines are the donor-like and acceptor-like levels in the graded buffer, and the purple line is the donor level in the substrate. The position of these levels with respect to the Fermi level (dotted black line) determines electron occupancy of the traps, and thus the accumulated charge.

Taking a constant field above the graded buffer for simplicity, the depletion distance $W = -d + \sqrt{d^2 + 2\varepsilon\Delta E/e^2 N}$ is 140 nm, where $d = 1.23$ μm is the thickness of the layer above the graded buffer, $N = 10^{15}\ \mathrm{cm}^{-3}$ is the net charge density, $\varepsilon = 12$ (13) is the relative permittivity of Si ($Si_{0.7}Ge_{0.3}$), and $\Delta E = 0.25$ eV is the potential energy difference. The unoccupied donor-like traps at the top of the graded buffer will have a sheet charge density of $WN = 1.4 \times 10^{10}\mathrm{cm}^{-2}$ which generates a field of $eWN/\varepsilon_{SiGe}$ = 1900 V/cm at the quantum well.

The change in threshold voltage comes from the electric field from the donor-like traps shifting the potential energy over the distance of the physical depth of the quantum well (61.5 nm) and the effective depth of the oxide dielectric when scaled to the permittivity of SiGe (7.2 nm). This results in an estimated peak shift of +13 mV from neutralization of the donor-like trap charge. While still smaller than the measured peak shift, the agreement is reasonable considering the ambiguous energy of the traps, and the order of magnitude estimate of their densities. We note that the sign of this shift will be flipped for p-type substrates, not from the doping itself, but from the substrate doping resulting in an accumulation of negative charge at the top of the graded buffer. Beneath this, the negatively charged traps in the graded buffer compensate the positively charged donors in the substrate. For the $10^{12}$ cm$^{-3}$ donors in the substrate, we assume an energy of 0.05 eV below the conduction band edge. They will be positively ionized by the change in the potential energy going to the graded buffer, meaning d ~ 0 and $\Delta E = 0.25$ eV, giving W = 18 μm. The substrate sheet charge density of $2 \times 10^9 \text{ cm}^{-2}$ can be shielded by negatively charged acceptor traps at the bottom of the graded buffer. Taking the density of acceptor-like traps to be $10^{15}$ cm$^{-3}$ means this is a narrow 20 nm-thick sheath at the bottom of a mostly net charge neutral graded buffer.

Generally, there are a wide range of possible densities and energies that can be ascribed to the donor-like and acceptor-like traps, but the experimental observation of a large positive peak shift support our assumptions above. If the overall density of traps in the graded buffer is larger than $10^{15}$ cm$^{-3}$, the predicted threshold shift from the ionized donor-like traps and the net neutrality of the acceptor-like traps and substrate donors both hold, only the depletion regions at the top and bottom of the graded buffer shrink. These depletion regions grow if the densities are smaller than $10^{15}$ cm$^{-3}$, and eventually the electric field from the substrate donors will come to dominate the threshold shift. This shift is small (2 mV) due to the large depletion distance (~ 20 μm). The choice of trap energy levels can change the picture qualitatively. Choices that produce a sheet of negative charge at the top of the graded buffer will change the sign of the threshold shift, while choices that produce charge neutrality at the top of the graded buffer will produce a threshold shift that is at most that produced by the donors in the substrate.

The band diagrams shown in FIG. S5 were generated using Genius Open TCAD [14], with an added materials library for HfO2 using $\varepsilon = 20$ and the band offsets from Ref. [15], and for SiGe using the parameters in Refs. [16,17]. The charge configuration shown in FIG. S5(b) comes from a simulation at 120 K, where all parts of the sample are still in contact with a reservoir. This charge configuration was frozen in for FIG. S5(c) and S5(d), which are performed at a lower temperature of 20 K.